\newif\ifUseJournal
\IfFileExists{IEEEtran.cls}{\UseJournaltrue}{\UseJournalfalse}
\ifUseJournal
\documentclass[journal]{IEEEtran}
\else
\documentclass[10pt,letterpaper,twocolumn]{article}
\usepackage[letterpaper,textwidth=7.16in,textheight=9.5in,headheight=12pt,headsep=13pt,top=.78in,columnsep=.24in]{geometry}
\usepackage{balance,times,amsthm,titlesec,enumitem,fancyhdr,caption}
\fancypagestyle{plain}{\fancyhf{}\fancyfoot[C]{\scriptsize Author proof}}
\renewcommand{\thesection}{\Roman{section}}
\renewcommand{\thesubsection}{\Alph{subsection}}

\titleformat{\section}{\normalfont\centering\scshape}{\thesection.}{.5em}{}
\titleformat{\subsection}{\normalfont\itshape}{\thesubsection.}{.5em}{}
\titlespacing*{\section}{0pt}{10pt plus 2pt minus 1pt}{4pt}
\titlespacing*{\subsection}{0pt}{7pt plus 1pt minus 1pt}{3pt}
\newcommand{\IEEEPARstart}[2]{\noindent\textsc{#1#2}}
\newenvironment{IEEEproof}{\begin{proof}}{\end{proof}}
\renewenvironment{abstract}{\par\small\bfseries\noindent\textit{Abstract}---}{\par}
\newenvironment{IEEEkeywords}{\par\small\bfseries\noindent\textit{Index Terms}---}{\par\smallskip}
\setlist{nosep,leftmargin=1.45em}
\newtheoremstyle{paper}{4pt plus 2pt minus 1pt}{4pt plus 2pt minus 1pt}{\normalfont}{1em}{\itshape}{.}{.4em}{}
\theoremstyle{paper}
\makeatletter
\renewcommand{\@maketitle}{\newpage\null\vskip-6pt\begin{center}{\fontsize{23}{26}\selectfont\@title\par}\vskip10pt{\large\@author\par}\end{center}\vskip8pt}
\makeatother
\AtBeginDocument{\setlength{\abovedisplayskip}{6pt plus 2pt minus 2pt}\setlength{\belowdisplayskip}{6pt plus 2pt minus 2pt}}
\AtBeginDocument{\lefthyphenmin=2\righthyphenmin=3\relax}
\fi

\usepackage{xcolor}

\usepackage{amsmath,amssymb,amsfonts,mathtools}
\usepackage{bm}
\usepackage{mathrsfs}
\usepackage{booktabs}
\usepackage{array}
\usepackage{cite}
\usepackage{microtype}

\usepackage{url}
\usepackage{balance}
\usepackage{comment}
\newtheorem{theorem}{Theorem}
\newtheorem{proposition}{Proposition}
\newtheorem{corollary}{Corollary}
\newtheorem{lemma}{Lemma}
\newtheorem{definition}{Definition}
\newtheorem{remark}{Remark}

\newcommand{\R}{\mathbb{R}}
\newcommand{\1}{\mathbf{1}}
\newcommand{\im}{\operatorname{im}}
\newcommand{\kerop}{\operatorname{ker}}
\newcommand{\diag}{\operatorname{diag}}
\newcommand{\spanop}{\operatorname{span}}
\newcommand{\supp}{\operatorname{supp}}

\newcommand{\Ac}{\mathcal{A}}

\newcommand{\od}{\odot}
\newcommand{\Fbar}{\check F}
\newcommand{\pbar}{\check p}

\newcommand{\Xc}{\mathcal{X}}

\title{From Aggregation to Approximate Algebraic Reductions of Finite Markov Chains}

\author{Francesco Sartori, Tommaso Grigoletto, and Francesco Ticozzi%
\thanks{The authors are with the Department of Information Engineering, University of Padova, Padova, Italy.}}

\begin{document}
\maketitle

\begin{abstract} 
We extend algebraic model reduction of finite Markov chains from exact to approximate models by establishing its equivalence with aggregation using full-support weighted partitions. Ordinary lumpability ensures that the aggregate process is itself Markovian for all initial distributions, while dynamic exactness ensures reconstruction of the original trajectories: we characterize both properties by algebraic invariance and commutation identities. A computable sensitivity measure bounds the reduction error independently of the choice of reconstruction map.
\end{abstract}


\section{Introduction}
\IEEEPARstart{F}{inite} Markov chains are employed to model stochastic
dynamics in a variety of application domains, where the size
of the state space often risk making the analysis of the resulting
models computationally prohibitive. Examples include interconnected systems
\cite{buchholz1994,buchholz1995}, the modeling of biochemical
reaction networks, where the number of microscopic configurations
grows combinatorially with the size of the system
\cite{ganguly2014}, and the analysis of molecular kinetics,
where reduced Markov models are used to describe transitions
between conformational states \cite{prinz2011}. Aggregation methods can then be used to reduce computational complexity and provide
effective descriptions of the dynamics at a level of detail
appropriate to the application
\cite{e2008}. A common problem in these applications is thus
that of constructing a reduced model that retains the desired {stochastic}
structure while preserving, exactly or approximately, the
relevant information of interest.

Model reduction for finite  Markov chains may also be viewed as a structure-preserving specialization of model reduction for linear systems. 
However, classical tools as minimal-realizations \cite{kalman1963}, balanced truncation and related methods based on reachability/observability Gramians, Hankel singular values, and a priori error bounds \cite{moore1981,glover1984}, cannot in general be applied naively when the state is a probability distribution and the reduced model is required to remain a Markov chain: the similarity transformations and projections that typically arise from minimal or balanced linear realizations need not preserve positivity, so the reduced dynamics need not be nonnegative or stochastic {\cite{Farina,cortese2025}}. In addition, every stochastic matrix has an eigenvalue at one, whereas the standard discrete-time balanced-truncation construction is formulated for Schur-stable realization. For these reasons, the standard methods for linear model reduction need not lead to a physically meaningful stochastic model.

State aggregation, on the other hand, addresses this structural constraint directly: microscopic states are grouped into macrostates and the original dynamics are replaced by a lower-dimensional stochastic model. Classical lumpability theory asks when the coarse process is itself Markovian and when its evolution can be computed exactly from the aggregate state \cite{kemeny1983,buchholz1994}. Closely related questions have long been formulated in linear-systems language. In particular, aggregation  was connected to invariant subspaces in \cite{delebecque1984}, and lumpability was related to observability in \cite{coxson1984}. Rogers and Pitman introduced intertwining conditions for Markov functions \cite{rogers1981}; Ledoux subsequently studied linear dynamics for  Markov chains functions and proportional dynamics \cite{ledoux2004}; and Gurvits and Ledoux developed a systematic linear-algebraic treatment of weak and strong lumpability, including a kernel-invariance characterization of strong lumpability \cite{gurvits2005}.
Recently, weighted state-space partitioning (WSP) has provided a useful common notation for several partition-based reduction notions and for quantitative error estimates \cite{michel2025}.

A complementary approach is provided by recent structure-preserving reduction methods for hidden Markov models, which we refer to as {\em algebraic reduction} \cite{grigoletto2023}. There, a finite probability space is represented as a commutative algebra and stochastic reduction maps are obtained by factoring the duals of conditional expectations projecting onto such an algebra. The algebra is selected so that the prescribed output statistics are reproduced {\em exactly} {for a chosen family of initial conditions}. Its extension to positive LTI systems with inputs and outputs has been presented in
\cite{cortese2025}, and its counterpart for quantum systems developed in {\cite{grigoletto2025quantum,grigoletto2024conditional,grigoletto2025continuous,grigolettopellegrini}}.

The starting observation of this note is that two distinct ingredients are included in the algebraic approach: the \emph{parametrization of an admissible reduction} and the \emph{exact reproducibility of the evolution with the reduced dynamics}.
{Our main contribution is to extend the scope of the algebraic approach to approximate models, by retaining the first ingredient independently of the second. Classical aggregation theory then allows us to characterize which information is preserved by the resulting stochastic realizations and to assess the sensitivity of the reduced dynamics to the choice of lifting.}

The main technical contributions are described next:
\begin{enumerate}
\item We formulate abstract partition-based Markov aggregation in system-theoretic terms through a reduction map $R$, an embedding map $J$, and reduced dynamics $\Fbar=RFJ$. {Ordinary lumpability ensures that the aggregate process is a self-contained Markov chain with the same transition matrix for all initial distributions, while dynamic exactness ensures that the reduced model reconstructs the original distribution at all times whenever $p_0\in\im J$.} We highlight the distinction between the (known) reduction relation $RF=\Fbar R$ and the reconstruction relation $FJ=J\Fbar$, and exploit both to organize the existing notions of ordinary lumpability, exact lumpability, deflatability, and dynamic exactness in a common geometric framework. {In doing} so, we collect and complement existing results, while providing a natural foundation {for establishing a connection} with algebraic reduction methods.
\item We show that full-support WSP reductions correspond to canonical stochastic factorizations of the duals of conditional expectations onto finite unital  algebras, which in turn identify  algebraic reductions. The equivalence concerns the reduction architecture only and does not a priori require any kind of exactness or additional property. This directly connects {classical} aggregation methods with the algebraic framework and allows us to extend the latter to approximate model reduction. We also provide an example showing that algebraic reduction may be able to reproduce exactly the {marginal trajectory} {for a prescribed initial distribution} {when neither ordinary lumpability nor dynamic exactness holds}.
\item {As consequences of this common parametrization,} we derive a unified way to characterize aggregation properties exploiting the conditional-expectation, and link  ordinary lumpability to the independence of the reduced transition matrix from the choice of the reference weights associated to the partitions. 
In the approximate case, we quantify the sensitivity to the weights of the WSP by introducing a dedicated index, which is then used to bound the error incurred by iterating the reduced dynamics.

\end{enumerate}

In this work, we deliberately focus on strong/ordinary lumpability and reconstruction-oriented WSP properties. Initial-distribution-dependent weak lumpability and higher-order Markov functions are treated in considerably greater generality in \cite{ledoux2004,gurvits2005} and are outside the scope of this note. {See Section~\ref{sec:litrev} for further discussion of the related literature.}

\section{Preliminaries}
\label{section:notions_of_aggregation}
\subsection{Setting}
Consider a discrete-time Markov chain assuming values on the alphabet $\Xc = \{1,\dots,n\}$. Let $p(t)\in\R^n$ denote the (column) vector of probabilities associated {with} the process marginal at time $t$, satisfying $p(t)\geq0$ entry-wise and $\1_n^Tp(t)=1$, with $\1_n$ the all-ones vector. Let the initial probability distribution be $p(0) = p_0$, and the discrete-time evolution be described by
\begin{equation}\label{eq:mc}
    p(t+1)=Fp(t),\qquad F\in\R^{n\times n},\quad F\ge0,\quad \1_n^TF=\1_n^T,
\end{equation}
so that $F_{sr}$ is the probability of moving from state $r$ to state $s$. Here $F\geq0$ is intended element-wise, i.e. $F_{sr}\geq0$ for all $s,r$. A matrix $F$ that satisfies both $F\geq0$ and $\1_n^TF=\1_n^T$ is a \textit{stochastic} matrix.

We denote by $\Omega$ a {\em partition} of $\Xc$, i.e. a set of disjoint sets $\Omega = \{\sigma_1,\dots,\sigma_m\}$ {with $\emptyset\ne\sigma_i\subseteq \Xc$}, $\sigma_i\cap\sigma_j=\emptyset$ for all $i\neq j$ and $\bigcup_{i=1}^m \sigma_i = \Xc$.
To a partition $\Omega$ we can associate a {\em weight set} $\{\alpha_i\}_{i=1}^m$ where $\alpha_i$ is a probability vector with {full support} on $\sigma_i$. Given a probability vector $p$, the partition $\Omega$ induces a decomposition of $p$, or {of }any vector in $\R^n${,} into \textit{blocks} (or subvectors) that have {support only} over a single subset $\sigma_j$.

\subsection{Classical aggregation notions}\label{ssec:ClasNot}
Following \cite{buchholz1994, bittracher2021}, we recall three definitions:
\begin{definition}\label{def:OrdLump}
Consider  a Markov chain \eqref{eq:mc}, and a partition $\Omega$ of its alphabet. We say {it is:
\begin{itemize}
\item   \emph{ordinarily lumpable} with respect to $\Omega$ if, for all $i,j\in\{1,\dots,m\}$,
\begin{equation}\label{eq:ordinarydef}
\sum_{r\in\sigma_i}F_{rs}=\sum_{r\in\sigma_i}F_{rs'}\qquad\forall s,s'\in\sigma_j.
\end{equation}
\item  \emph{exactly lumpable} with respect to $\Omega$ if, for all $i,j\in\{1,\dots,m\}$,
\begin{equation}\label{eq:exactdef}
\sum_{r\in\sigma_j}F_{sr}=\sum_{r\in\sigma_j}F_{s'r}\qquad\forall s,s'\in\sigma_i.
\end{equation}
\item \emph{deflatable}  with respect to a pair $(\Omega,\{\alpha_i\})$  if, for all $i$, all $s\in\sigma_i$ and all $r\in\{1,\dots,n\}$,
\begin{equation}\label{eq:deflatable}
    F_{sr}=\alpha_i(s)\sum_{u\in\sigma_i}F_{ur}.
\end{equation}
\end{itemize}
    }
\end{definition}
These notions admit the following interpretations:\\
1) {Ordinary lumpability} requires the probability of jumping from $s$ to a given block to depend only on the block of $s$. As shown in \cite{buchholz1994}, this allows one to build an $m$-dimensional model whose state components at time $t$ {is} the probability of each block under the original chain, for every initial distribution.\\
2) {Exact lumpability} requires the probability of entering $s$ from {a uniform distribution on }a given block to depend only on the block of $s$.
As shown in \cite{buchholz1994}, this allows one to build an $m$-dimensional model that reproduces the evolution of block-uniform distributions.\\
3) {Deflatability} requires the probability of moving from $r$ to $s$ to factor into the probability of reaching the block of $s$ from $r$ and a weight $\alpha_i(s)$ that does not depend on $r$. In this case one obtains an $m$-dimensional model that reproduces the evolution of {distributions initialized} according to $\alpha$ within the blocks.

\subsection{Abstract aggregation and weighted state-space partitions}
\label{sec:aggregation}
\label{sec:WSP}

Following \cite{michel2025}, we provide an abstract definition of an \textit{aggregation}.
An aggregation of dimension $m$ is specified by a {\em reduced matrix} $\Fbar\in\R^{m\times m}$, an {\em embedding map} $J\in\R^{n\times m}$, and a {\em reduced initial condition} $\pbar_0 \in \R^m$, or alternatively, a {\em reduction matrix} $R\in \R ^{m\times n}$ such that $\pbar_0 = R p_0$. The reduced trajectory is given by $\pbar(t+1)=\Fbar\pbar(t)$ with $\pbar(0) = \pbar_0$ and the embedding map is used to lift the reduced state onto $\R^n$.

It should be noted that, in this definition of aggregation, there are no requirements about positivity or stochasticity of the reduced model. To ensure a Markov transition structure, we need to further specialize this abstract framework.

The WSP formalism of \cite{michel2025} specializes the abstract definition of aggregation by introducing an explicit construction of the reduction map $R$ and the injection map $J$ based on the pair $(\Omega,\{\alpha_i\})$, thus connecting the partition and weights introduced in the previous {subsections} with the abstract aggregation defined above.
Let $\Omega$ be a partition of $\Xc$. Denote by $a_i\in\{0,1\}^n$ the indicator of $\sigma_i$, and let $\alpha_i$ be a probability vector with full support on $\sigma_i$. Formally, a {\em {weighted state-space partition (WSP)}} aggregation is identified by a selection of $\{\sigma_i,\alpha_i\}_{i=1}^m,$ or, equivalently, by a pair $(R,J)$ where
\begin{equation}\label{eq:wsp}
R^T=\begin{bmatrix}a_1& \dots& a_m\end{bmatrix},\qquad
J=\begin{bmatrix}\alpha_1&\cdots&\alpha_m\end{bmatrix}.
\end{equation}
Note that, for $i\neq j$, the supports of $\alpha_i$ and $\alpha_j$ are disjoint and $\1^T\alpha_i=1$, hence
\(
    RJ=I_m.
\)
In this construction, the reduced dynamics is determined by
\begin{equation}\label{eq:Fbar}
 \Fbar:=RFJ, \quad \pbar_0 = R p_0{.}
\end{equation}
Since $R$ and $J$ map probability vectors into probability vectors by construction, they are stochastic, and thus $\Fbar$ is stochastic as well: consequently, a WSP produces a stochasticity-preserving aggregation. In what follows, we restrict our attention to this type of aggregation.

Within this framework, we can introduce the fourth and last aggregation notion that is of concern in this work:
\begin{definition}[Dynamic exactness]\label{def:DynExac}
    A full-support WSP aggregation described by $(R,J)$ is said to be dynamically exact if the condition $FJ = J\Fbar$ holds.
\end{definition}
The motivation for this definition comes from the computation of the reconstruction error, which leads to the error bound \eqref{eq:errBound} presented in the next {subsection}: {dynamic exactness ensures that the reconstruction error can never exceed the error in the initial {reconstruction}}.

\subsection{Errors and bounds}

The next lemma is instrumental in obtaining key bounds on the errors associated {with} a given aggregation.

\begin{lemma} \label{lem:Error}
    Let $\Sigma_1: x(t+1)  = A x(t)$ and $\Sigma_2: y(t+1) = By(t)$ be two Markov chains as in \eqref{eq:mc} of dimensions $n_1$ and $n_2$. Choose $K\in\R^{n_1\times n_2}$ and define the corresponding approximation error $e(t) = x(t) - Ky(t)$. Then the following bound holds:
    \begin{equation}\label{eq:bound}
         \|e(t)\|_1 \leq \|e_0\|_1 + t\| AK-KB\|_1
    \end{equation}
where $e_0=e(0)$ and $\|\cdot\|_1$ denotes the vector $1$-norm or its induced matrix norm.
\end{lemma}

\begin{IEEEproof}
    Substituting the model dynamics in the error leads to $e(t+1) = Ax(t) -KBy(t)$. Adding and subtracting $AKy(t)$, the expression can be written as $e(t+1) = Ae(t) + (AK-KB)y(t)$ and its iteration gives $e(t) = A^te(0) + \sum_{k=0}^{t-1} A^{t-1-k}(AK-KB)y(k)$. Computing the {$1$-norm}, applying the triangle inequality and the sub-multiplicativity of the induced norm, and finally using $\|A\|_1 =1$, $\|y(t)\|_1 = 1$ by Markov chain structure, we obtain the statement.
\end{IEEEproof}
In general, we can identify the first term on the right-hand side of {\eqref{eq:bound}} as the error in the initial condition and the second one as the error due to the discrepancy in the evolution of the model. We next specialize the analysis to two situations of interest.

Letting $\Sigma_1$ take the role of  the original Markov chain and $\Sigma_2$ represent the reduced one, we can apply Lemma \ref{lem:Error} to bound the {\em reconstruction error}: \[e(t) = p(t) - J\pbar(t).\] We get
\begin{equation}\label{eq:errBound}
\|e(t)\|_1\le \|e(0)\|_1+t\|FJ-J\Fbar\|_1,
\end{equation}
which is analogous to the bound derived in \cite{michel2025}.
Using Lemma \ref{lem:Error} and in particular Equation \eqref{eq:errBound}, we can note that $FJ-J\Fbar=0$ (i.e. dynamic exactness) ensures that $\|e(t)\|_1 \leq \|e(0)\|_1$ for any $t\geq0$.

On the other hand, reversing the {roles} and setting $\Sigma_1$ to be the reduced Markov chain and $\Sigma_2$ to be the original one, one can use the same relation to bound the {\em reduction error}: \[\check e(t)=\pbar(t)-Rp(t).\] Since $\pbar_0=Rp_0$, we obtain
\begin{equation}\label{eq:AggBound}
    \|\check e(t)\|_1\le t\|RF-\Fbar R\|_1.
\end{equation}
In this case, $RF-\Fbar R=0$ ensures no reduction error.

\section{A Systems-Theoretic Perspective on
Aggregation}

\subsection{Intertwining and invariance properties}

We next characterize the aggregation conditions defined in Section \ref{section:notions_of_aggregation} from a geometric perspective, and link them to the intertwining relations that make the dynamic terms in the bounds \eqref{eq:errBound} and \eqref{eq:AggBound} vanish.
\begin{proposition}
\label{prop:wsp}
Let $(R,J)$ be a WSP pair associated with $(\Omega,\{\alpha_i\})$ and let $\Fbar=RFJ$. Then:
{\small
\begin{align}
    \begin{tabular}{@{}r@{}} ordinary \\ lumpability \end{tabular}\,\Leftrightarrow\, &\;RF=\Fbar R \,\Leftrightarrow\, \kerop (R)\text{ is }F\text{-invariant}, \label{eq:quotient}\\
    \begin{tabular}{@{}r@{}} dynamic \\ exactness \end{tabular}\;\Leftrightarrow\; &\;FJ=J\Fbar \,\Leftrightarrow\, \im (J) \text{ is }F\text{-invariant}. \label{eq:embedding}
\end{align}}
\end{proposition}
\begin{IEEEproof}
\emph{ Equivalences in \eqref{eq:quotient}. }
By construction the following holds: $(RF)_{is} = \sum_{r\in\sigma_i} F_{rs}$ and $ (\Fbar R)_{is} = \Fbar_{i,\omega(s)}$, where $\omega: \Xc \to \{1,\dots,m\}$ returns the index of {the }set in $\Omega$ containing the argument. Thus, assuming ordinary lumpability of $\Omega$, the left term is constant for any element in the same set, say $\xi_{ij}$ {for $s\in\sigma_j$}. {Letting} $j=\omega(s)$, the second term corresponds to:
    \begin{equation*}
        (\Fbar R)_{is}=\sum_{r\in\Xc}(RF)_{ir}\,J_{rj}=\sum_{r\in\sigma_{j}}\xi_{ij}\,\alpha_{j}(r)=\xi_{ij},
    \end{equation*}
    where we used $\1^T \alpha_j =1$. Consequently, repeating {this argument} {for each entry}, $RF= \Fbar R$. Conversely, assuming $RF= \Fbar R$, for any $s\in \sigma_j$ {we have} $\sum_{r\in\sigma_i}F_{rs}=\Fbar_{ij}$, which coincides with \eqref{eq:ordinarydef}.
    If $RF=\Fbar R$, then assuming $x\in\kerop R$ we get $RFx = \Fbar R x = 0$, hence $Fx\in\kerop R$.
    Conversely, let $x\in\R^n$. Since $R(x-JRx)=Rx-RJRx=0$, we have $x-JRx\in\kerop R$, so by the $F$-invariance hypothesis $RF(x-JRx)=0$, i.e.\ $RFx=RFJRx=\Fbar Rx$, thus \eqref{eq:quotient} holds.

    \emph{ Equivalences in \eqref{eq:embedding}. } The first equivalence of the second chain is the definition itself. For the second one, assuming that $FJ=J\Fbar$, we have that  $\forall x\in\im J, \exists v\in \R^m: x=Jv$, and consequently $Fx = FJv = J\Fbar v \in \im J$, proving the implication. Conversely, assume $\im J$ is $F$-invariant and let $v\in\R^m$. Then $FJv\in\im J$, so $FJv=JRFJv=J\Fbar v$, so $FJ=J\Fbar$.
\end{IEEEproof}

\begin{remark} Relation \eqref{eq:quotient} says that directions discarded by $R$ never influence the reduced dynamics. It is a \emph{reduction} property which creates a ``quotient'' dynamics: the original states are divided into equivalence classes, where $x\sim y$ if  $x-y\in\ker(R),$ and, whenever the intertwining relation \eqref{eq:quotient} holds, then the reduced dynamics tracks the evolution of such classes.
On the other hand, relation \eqref{eq:embedding} says that lifted reduced states form an invariant subspace; it is an \emph{embedding} or reconstruction property. Of course, these properties do not coincide, in general.
Relation \eqref{eq:quotient} is the classical strong-lumpability criterion expressed as kernel invariance in \cite{gurvits2005}; related intertwining relations go back to \cite{rogers1981,delebecque1984,coxson1984}. More connections with classical notions are discussed in the next subsection. {By combining the above result with \eqref{eq:AggBound}, ordinary lumpability implies $\check e(t)=0$ for all $t\geq0$.}
\end{remark}

Another relevant geometric result has been {established in \cite{michel2025}}, showing that exact lumpability and deflatability are special cases of dynamic exactness. We recall the main statement here.
\begin{proposition}[\cite{michel2025}]
\label{prop:special}
Under the assumptions of Proposition~\ref{prop:wsp}, {deflatability is equivalent to $\im F\subseteq\im J$, or $JRF=F$, and hence implies dynamic exactness.} Moreover, if $\alpha_i=a_i/|\sigma_i|$, exact lumpability is equivalent to dynamic exactness.
\end{proposition}

\begin{table*}[t]
\caption{Aggregation notions in a system-theoretic framework}
\label{tab:notions}
\centering
\setlength{\tabcolsep}{2pt}
\footnotesize
\begin{tabular*}{\textwidth}{@{\extracolsep{\fill}}p{.154\textwidth}p{.186\textwidth}p{.18\textwidth}p{.177\textwidth}p{.254\textwidth}@{}}
\toprule
Lumpability notion & Intertwining characterization &Invariance characterization & Algebraic characterization & Preserved information \\
\midrule
Ordinary lumpability & $RF=\Fbar R$ & $\kerop (R)$ is $F$-inv. & {$\mathcal{A}$ is $F^T$-inv.} & exact macrostate evolution for all $p_0$ \\

Dynamic exactness & $FJ=J\Fbar$ & $\im (J)$ is $F$-inv. &$D_p\mathcal{A}$ is $F$-inv.& exact reconstruction for $p_0\in\im J$ \\

\enspace Exact lumpability & (if $\alpha_i = a_i/|\sigma_i|$) $FJ = J\check{F}$ & & & uniform-within-block trajectories \\

\enspace Deflatability & $JRF=F$ & $\im F\subseteq\im J$ && {exact reconstruction for $t\geq1$ if initialized with $Rp(1)$} \\
\bottomrule
\end{tabular*}
\end{table*}
{For deflatability, or exact lumpability with uniform weights, \eqref{eq:errBound} thus bounds the reconstruction error by $\|e(0)\|_1$.}

Table \ref{tab:notions} summarizes the relations discussed so far, further highlighting the preserved information for each notion and the invariance forms. Notice how ordinary lumpability is a reduction-dependent condition, whereas exact lumpability and deflatability concern reconstruction through the chosen lifting.

\subsection{Relation with the literature}\label{sec:litrev}
{It is useful to place}, where possible, these relations within the classical literature. For a fixed partition, {\em strong lumpability} requires the lumped process to be Markov {with the same transition matrix} for every initial distribution. In the present notation, \cite[Theorem 12]{gurvits2005} yields exactly the invariance condition $F\kerop R\subseteq\kerop R$, hence \eqref{eq:quotient}. The reduction-based part of Proposition~\ref{prop:wsp} {is thus a reformulation of an existing criterion}, and has its natural place  beside the reconstruction relation within the proposed geometric framework. We have observed that ordinary lumpability implies null error in the reduced evolution: a similar result has been derived in \cite{buchholz1994}.
The embedding-related results are closer in spirit to Rogers--Pitman-type constructions \cite{rogers1981} and to the proportional-dynamics formulation studied by Ledoux \cite{ledoux2004}. Those conditions incorporate a stochastic lifting that specifies how the probabilities of groups are distributed among single states. {For the stationary weights of a regular chain, both intertwining relations appear in \cite[Sec.~6.4, eqs.~(3), (4)]{kemeny1983}.} {When ordinary lumpability and deflatability hold jointly, $F=J\Fbar R$, so the microscopic {distribution} can be reconstructed from the reduced trajectory for all $t\geq1$ and any initial distribution. This follows directly from $JRF=F$ and $RF=\Fbar R$. {See also \cite[Prop.~2.6]{bittracher2021}.}}

Weighted generalizations of exact lumpability have also been considered in the context of biochemical reaction networks in \cite{ganguly2014}. In our notation, the compatibility condition therein corresponds precisely to the embedding relation $FJ=J\check F$. This condition is used to establish weak lumpability and exact reconstruction for compatible initial distributions, as well as asymptotic reconstruction under suitable ergodicity assumptions. Our geometric characterization thus provides a common representation of these reconstruction properties and the classical quotient-based notion of ordinary lumpability.

A related construction is employed in \cite{e2008} to obtain optimal partitions of complex networks. For a prescribed partition and time horizon $t$, their optimal prediction approach yields, in our notation, the reduced matrix $RF^tJ$, where $J$ is determined by the conditional distributions associated with the stationary probability. For $t=1$, this coincides with our reduced dynamics. While their approach is aimed at the optimal selection of a partition, our focus is on the structural properties of the resulting reduction, allowing for arbitrary reference probabilities and separating reduction and reconstruction conditions. Notice that either intertwining relation ensures that $RF^tJ=(RFJ)^t$, thus providing sufficient conditions for the finite-horizon reductions to define a single autonomous Markov model.

{Our aim is thus not to introduce new aggregation notions, but to exploit their unified geometric characterization to extend algebraic reduction beyond exactness.}

\section{The Algebraic Reduction Framework}
We recall the finite classical specialization to Markov chains of the algebraic reduction framework proposed for {hidden Markov} models (HMMs) in \cite{grigoletto2023}. In that work, {given the sample space $\Xc=\{1,\ldots,n\},$}  not only probability vectors, but also random variables (and events, as indicator functions) are described as vectors in $\R^n.$ Equip $\R^n$ with element-wise multiplication $x\od y$. Every unital subalgebra $\Ac\subseteq\R^n$ admits a {unique atomic basis up to ordering} $\{a_1,\ldots,a_m\}$ of pairwise disjoint ``indicator vectors'' (that is, vectors with elements either zero or one) satisfying
\begin{equation}\label{eq:atoms}
 a_i\od a_j=\delta_{ij}a_i,\qquad \sum_{i=1}^m a_i=\1_n.
\end{equation}
Hence, unital subalgebras of $\R^n$ are in one-to-one correspondence with {$\sigma$-algebras} of events for which those $a_i$ identify atomic elements, as well as with partitions of the finite {state} space. In the following, conditioning onto $\Ac$ is thus equivalent to conditioning on the corresponding $\sigma$-algebra (see \cite{grigoletto2023} for details).

Let $p>0$ be a {reference }probability vector. In this linear algebraic representation, the conditional expectation of an observable $x\in\R^n$ onto $\Ac$ with respect to $p$ is
\begin{equation}\label{eq:CE}
{\mathbb E_{\Ac,p}x}=\sum_{i=1}^m a_i\frac{(p\od a_i)^Tx}{p^Ta_i}.
\end{equation}
Its transpose admits the factorization \cite[Prop.~2]{grigoletto2023}
\begin{equation}\label{eq:factor}
\mathbb{E}_{\Ac,p}^T=JR,
\end{equation}
where
\begin{equation}\label{eq:algRJ}
R^T=\begin{bmatrix}a_1& \cdots& a_m\end{bmatrix},\quad
J=\begin{bmatrix}
\dfrac{p\od a_1}{p^Ta_1}&\cdots&\dfrac{p\od a_m}{p^Ta_m}
\end{bmatrix}.
\end{equation}
The matrices are stochastic, satisfy $RJ=I_m,$ and will play the role of the reduction and embedding map in this framework (hence, we adopt the same naming used for WSP pairs). It is easy to show that both $\mathbb E_{\Ac,p}$ and $\mathbb E_{\Ac,p}^T$ are idempotent, but in general not {self-adjoint}.

In \cite{grigoletto2023}, this factorization is central in an {\em exact HMM reduction procedure}: standard Markov chains can be seen as a special case of {HMMs,} and the same approach can be applied.

{For reconstruction of the full distribution, the} reduction method starts by determining the {\em reachable space} $\mathscr{R}$ as the smallest invariant subspace containing all the initial conditions $p_0$ of interest, {and, in the full-support setting considered here, constructs a suitable {\em reference probability vector $p>0$} and {the smallest unital} algebra $\Ac$ {for this $p$} such that} \[\mathscr{R}\mathrel{{\subseteq}} D_p\Ac,\] where $D_p:=\diag(p).$ The set $D_p\Ac$ does not need to be a subalgebra under the standard pointwise product, but it is algebraically isomorphic to $\Ac$ when endowed with the modified product
\begin{equation}\label{eq:distortedproduct}
 x\od_p y:=D_p\big[(D_p^{-1}x)\od(D_p^{-1}y)\big].
\end{equation}
The reference distribution $p$ therefore determines a ``distorted'' version of the same coarse algebra, which contains the trajectories of interest.

{In addition, $D_p\Ac$ is the set of fixed points of the projection $\mathbb E^T_{\Ac,p}=JR$, since the columns of $J$ are positive multiples of $D_pa_i$.}

One can then use these factors  to define a smaller stochastic model as
\(\check F=RFJ,\)
{which reproduces the trajectories of interest exactly: for $x\in\mathscr R$, both $JRx=x$ and $JRFx=Fx$ hold, by invariance of $\mathscr R$. Thus $J\check F^t Rp_0=F^tp_0$ for every admissible $p_0$ and all $t\geq0$. Any output computed from these distributions is then reproduced exactly.} Stochasticity of $R,J$ ensures stochasticity of $\check F$.

\section{WSP as Algebraic Reduction Beyond Exactness}
We next show how the  algebraic construction illustrated above may be used as a \emph{parametrization} for a family of structure-preserving reductions even when exact reconstruction is not available, or not required.
The next theorem is the central bridge between WSP and the algebraic construction. It relates the structure of the two methods without any exactness assumptions.

\begin{theorem}[Equivalence of WSP and algebraic factorizations]\label{thm:equiv}
{WSP pairs $(R,J)$ coincide with the canonical conditional-expectation factorizations \eqref{eq:algRJ} associated with strictly positive reference probabilities (for a fixed ordering of the atoms).}
More precisely:
\begin{enumerate}
\item Given a unital algebra $\Ac$ with atoms $a_i$ and $p>0$, the factors in \eqref{eq:algRJ} give the WSP associated with $\sigma_i=\supp(a_i)$ and
\begin{equation}\label{eq:alphap}
 \alpha_i=\frac{p\od a_i}{p^Ta_i}.
\end{equation}
\item Conversely, given a WSP associated {with} $\{\sigma_i,\alpha_i\}_{i=1}^m$, let
\begin{equation}\label{eq:pfromalpha}
 \Ac=\spanop\{a_1,\ldots,a_m\},\qquad
 p=\sum_{i=1}^m\lambda_i\alpha_i,
\end{equation}
for arbitrary $\lambda_i>0$, $\sum_i\lambda_i=1$. Then \eqref{eq:algRJ} reproduces the WSP pair.
\end{enumerate}
\end{theorem}
\begin{IEEEproof}
Part 1 follows from \eqref{eq:atoms}: each vector in \eqref{eq:alphap} is a probability distribution with full support on $\sigma_i$, and \eqref{eq:algRJ} has the WSP form. For part 2, disjoint supports give $p\od a_i=\lambda_i\alpha_i$ and $p^Ta_i=\lambda_i$, hence \eqref{eq:alphap} returns $\alpha_i$.
\end{IEEEproof}

{The normalized restrictions of $p$ in \eqref{eq:alphap} coincide with the compatible weights of \cite[Def.~3]{michel2025}.} The coefficients $\lambda_i$ show that the reference distribution is not uniquely determined by a WSP: two strictly positive reference probabilities induce the same $J$  when they have the same normalized restrictions to all blocks. Thus the partition selects the observable algebra $\Ac$ and $\kerop R$, while the WSP weights select the distorted version $D_p\Ac=\im J$.

Combining Theorem \ref{thm:equiv} with Proposition \ref{prop:wsp} yields the following algebraic interpretation.

\begin{corollary}
\label{cor:alg}
Let $(R,J)$ be generated by $(\Ac,p)$ as in \eqref{eq:algRJ}, and let $\Fbar=RFJ$. Then:
\begin{align}
\text{ordinary lumpability}
&\iff F^T\Ac\subseteq\Ac, \label{eq:algordinary}\\
\text{dynamic exactness}
&\iff F(D_p\Ac)\subseteq D_p\Ac. \label{eq:algdynamic}
\end{align}
For uniform $p$, $D_p\Ac$ is a rescaled copy of $\Ac$, and exact lumpability is equivalent to $F\Ac\subseteq\Ac$.
\end{corollary}
\begin{IEEEproof}
Recall that
$\mathbb E^T_{\Ac,p}=JR.$
From the definition of the factors \eqref{eq:algRJ}, it follows that
\begin{equation}\label{eq:kernim}
  \kerop R=\Ac^\perp,\qquad \im J=D_p\Ac.
 \end{equation}
Combining Proposition \ref{prop:wsp} and \eqref{eq:kernim}, we have that ordinary lumpability is equivalent to invariance of $\Ac^\perp$ under $F$, hence to invariance of $\Ac$ under $F^T$. The second condition follows from $\im J=D_p\Ac$ and Proposition \ref{prop:wsp}.
\end{IEEEproof}

Corollary \ref{cor:alg} exposes a useful duality: ordinary lumpability depends only on the partition/algebra and is an observable-side invariance condition, whereas reconstruction exactness also depends on the within-block weights and is a state-side invariance condition for the distorted realization algebra.

{In particular, if $F$ is reversible with respect to a strictly positive stationary distribution $\pi$, and the reference probability is chosen as $p=\pi$ (as in \cite{e2008}), the two notions coincide. In fact, detailed balance yields $FD_\pi=D_\pi F^T$, so that $F^T\Ac\subseteq\Ac$ if and only if $F(D_\pi\Ac)\subseteq D_\pi\Ac$. This equivalence need not hold for general dynamics or weights.}

The algebraic framework also {offers a convenient}, unified way to identify aggregation properties exploiting the (generally non-orthogonal) projection  $\mathbb E_{\Ac,p}^T.$

\begin{proposition}[Projection identities]\label{prop:projection}
Let $P:=JR=\mathbb E_{\Ac,p}^T$. Then
\begin{align}
\text{ordinary lumpability} &\iff PF=PFP, \label{eq:PF}\\
\text{dynamic exactness} &\iff FP=PFP, \label{eq:FP}\\
\text{both properties} &\iff FP=PF, \label{eq:commute}\\
\text{deflatability} &\iff PF=F. \label{eq:deflP}
\end{align}

\end{proposition}
\begin{IEEEproof}
Ordinary lumpability gives $RF=\Fbar R$ and therefore
$PF=JRF=J\Fbar R=JRFJR=PFP$. Conversely, $PF=PFP$ implies, after multiplication by $R$ on the left and using $RJ=I$, that $RF=RFJR=\Fbar R$. {Similarly, if $FJ=J\Fbar$, then $FP=FJR=J\Fbar R=PFP$. Conversely, multiplying $FP=PFP$ on the right by $J$ and using $RJ=I_m$ gives $FJ=J\Fbar$.} Hence the two properties hold simultaneously iff $PF=PFP=FP$, that is, iff $F$ and $P$ commute. {Finally, Proposition \ref{prop:special} gives deflatability} iff $JRF=F$, namely $PF=F$.
\end{IEEEproof}

{Thus reduction and reconstruction exactness correspond to left- and right-compression identities, respectively, and hold jointly precisely when $F$ and $P$ commute.}

{The following result expresses  \cite[Thm.~6.3.2]{kemeny1983}, \cite[Thm.~2.2]{bittracher2021} in terms of the reference probability.}

\begin{theorem}[Reference-weight independence characterizes ordinary lumpability]\label{thm:weightind}
Fix a partition $\Omega$ and a reduction matrix $R$. Let $\mathfrak J_\Omega$ denote all WSP embeddings $J$ whose columns are full-support probability vectors on the corresponding blocks, and define
\begin{equation}\label{eq:FJfamily}
 \Fbar_J:=RFJ,\qquad J\in\mathfrak J_\Omega.
\end{equation}
Then the following are equivalent:
\begin{enumerate}
\item $\Omega$ is ordinarily lumpable for $F$;
\item $\Fbar_J$ is independent of $J\in\mathfrak J_\Omega$;
\item the algebraic reduced matrix $R F J$, with $(R,J)$ as in \eqref{eq:algRJ}, is independent of the reference probability $p>0$.

\end{enumerate}
When these conditions hold, the common reduced matrix is the unique $\Fbar$ satisfying $RF=\Fbar R$.
\end{theorem}
\begin{IEEEproof}
If $\Omega$ is ordinarily lumpable, by Proposition \ref{prop:wsp} $RF=\Fbar R$. Thus, for every $J\in\mathfrak J_\Omega$,
$RFJ=\Fbar RJ=\Fbar$, proving independence.

Conversely, assume $RFJ$ is independent of the admissible lifting. Fix an origin block $\sigma_j$. The $j$th column is
\begin{equation*}
 (RFJ)e_j=\sum_{s\in\sigma_j}\alpha_j(s)\,RFe_s.
\end{equation*}
{For any $s,s'\in\sigma_j$ with $s\ne s'$, choose a full-support weight $\alpha_j$ and let $\alpha'_j=\alpha_j+\varepsilon(e_s-e_{s'})$ for sufficiently small $\varepsilon>0$. This is still a full-support probability vector. Keeping the weights on the other blocks fixed, we obtain two admissible embeddings. By hypothesis their reduced matrices coincide, so that
\[
 0=\varepsilon RF(e_s-e_{s'}).
\]
Hence $RFe_s=RFe_{s'}$. Repeating the argument for all pairs in each block yields \eqref{eq:ordinarydef}. The equivalence of items 2 and 3 follows from Theorem~\ref{thm:equiv}: every admissible $J$ is obtained from a strictly positive $p$ and conversely. Finally, any matrix $M$ satisfying $RF=MR$ must satisfy $M=MRJ=RFJ$, proving uniqueness.}
\end{IEEEproof}

{One implication was already implicit in \cite[Sec.~4.2]{michel2025}.} For a fixed partition/algebra, ordinary lumpability is thus {equivalent to requiring the reduced dynamics} to be independent of the lifting choice. The within-block weights remain relevant only for the lifted realization $\im J=D_p\Ac$ and for reconstruction properties such as \eqref{eq:algdynamic}.

{In contrast, for an irreducible chain and a fixed partition, there is at most one dynamically exact embedding (cf. \cite{ganguly2014}). Indeed, let $\pi$ be the unique stationary distribution of $F$ and $\check\pi$ a stationary distribution of $\Fbar$. If $FJ=J\Fbar$, then $FJ\check\pi=J\check\pi$, so that $\pi=J\check\pi$ and $\check\pi=R\pi$. Thus the weights must be $\alpha_i=(\pi\od a_i)/(\pi^Ta_i)$: the only candidate for dynamic exactness is the embedding associated with the stationary reference probability.}

\begin{corollary}[distance from lumpability]\label{cor:sensitivity}
For a fixed partition $\Omega$, define the worst-case sensitivity of the {reduced model} with respect to the embedding as
\begin{equation}\label{eq:Delta}
\Delta_\Omega(F):=\sup_{J_1,J_2\in\mathfrak J_\Omega}
\|RFJ_1-RFJ_2\|_1 .
\end{equation}
Then
\begin{equation}\label{eq:Deltaexplicit}
\Delta_\Omega(F)=
\max_j\ \max_{s,s'\in\sigma_j}\|RF(e_s-e_{s'})\|_1,
\end{equation}
and $\Delta_\Omega(F)=0$ if and only if $\Omega$ is ordinarily lumpable.
\end{corollary}
\begin{IEEEproof}
{Fix a block $\sigma_j$ and set $v_s=RFe_s$, $s\in\sigma_j$. Let $\alpha_j^{(1)}$ and $\alpha_j^{(2)}$ be the weights of two admissible embeddings. The difference between the corresponding columns of the reduced matrices is
\begin{align*}
 RF(J_1-J_2)e_j
 &=\sum_{s,s'\in\sigma_j}\alpha_j^{(1)}(s)\alpha_j^{(2)}(s')
       (v_s-v_{s'}).
\end{align*}
Since the coefficients are nonnegative and sum to one, its $1$-norm is bounded by $\max_{s,s'\in\sigma_j}\|v_s-v_{s'}\|_1$. Taking the maximum over $j$ gives the upper bound in \eqref{eq:Deltaexplicit}.

Conversely, choose $j,s,s'$ attaining the maximum in \eqref{eq:Deltaexplicit}, and a full-support weight $\alpha_j$ on $\sigma_j$. For $0<\varepsilon<1$, consider the two weights $(1-\varepsilon)e_s+\varepsilon\alpha_j$ and $(1-\varepsilon)e_{s'}+\varepsilon\alpha_j$, keeping the weights on the other blocks fixed. Both embeddings are admissible and their reduced matrices differ only in column $j$, by $(1-\varepsilon)(v_s-v_{s'})$. Letting $\varepsilon\to0$ gives the reverse inequality. The last assertion follows from Theorem~\ref{thm:weightind}.}
\end{IEEEproof}
The quantity \eqref{eq:Delta} gives a direct approximate counterpart of Theorem~\ref{thm:weightind}: it measures how strongly the reduced transition law depends on the arbitrary within-block reconstruction weights. Equation \eqref{eq:Deltaexplicit} also makes it computable without optimization over liftings. {In fact, $\Delta_\Omega(F)\leq\varepsilon$ is precisely the condition for $\varepsilon$-almost lumpability in \cite[Def.~2.8, eq.~(8)]{bittracher2021}. Corollary~\ref{cor:sensitivity} thus gives this measure a direct interpretation in terms of the choice of the reference probability.}

Lastly, we can exploit $\Delta_\Omega(F)$ to derive a bound
for the reduction error that is independent of the embedding.

\begin{proposition}[Weight-independent reduction error bound]
\label{prop:reductionbound}
Let $(R,J)$ be a WSP pair associated with a partition $\Omega$
and let $\Fbar=RFJ$. Then
\begin{equation}\label{eq:reductiondefectbound}
    \|RF-\Fbar R\|_1\leq\Delta_\Omega(F).
\end{equation}
Consequently, for any initial distribution $p_0$ and any
$t\geq0$, the reduction error satisfies
\begin{equation}\label{eq:weightindependentbound}
    \|\check e(t)\|_1\leq t\Delta_\Omega(F).
\end{equation}
\end{proposition}

\begin{IEEEproof}
Let $s\in\sigma_j$, and denote by $e_s\in\R^n$ and
$e_j\in\R^m$ the corresponding canonical basis vectors.
By construction of the WSP pair $(R,J)$, we have
\[
Re_s=e_j,\qquad
Je_j=\alpha_j=\sum_{u\in\sigma_j}\alpha_j(u)e_u.
\]
Hence, recalling that $\Fbar=RFJ$, we obtain
\begin{align*}
(RF-\Fbar R)e_s
&=RFe_s-RFJRe_s\\
&=RFe_s-RFJe_j\\
&=RFe_s-RF\alpha_j\\
&=RFe_s-\sum_{u\in\sigma_j}\alpha_j(u)RFe_u.
\end{align*}
Since $\alpha_j$ is a probability vector supported on
$\sigma_j$, we have $\sum_{u\in\sigma_j}\alpha_j(u)=1$,
and thus
\[
RFe_s=\sum_{u\in\sigma_j}\alpha_j(u)RFe_s.
\]
Substituting this expression above yields
\[
(RF-\Fbar R)e_s
=\sum_{u\in\sigma_j}\alpha_j(u)RF(e_s-e_u).
\]
Taking the $1$-norm and using the triangle inequality,
we obtain
\begin{align*}
\|(RF-\Fbar R)e_s\|_1
&\leq\sum_{u\in\sigma_j}\alpha_j(u)
    \|RF(e_s-e_u)\|_1\\
&\leq\max_{u\in\sigma_j}\|RF(e_s-e_u)\|_1\\
&\leq\Delta_\Omega(F),
\end{align*}
where the last inequality follows from
\eqref{eq:Deltaexplicit}.
Finally, since the induced matrix $1$-norm is the maximum
of the column $1$-norms, we obtain
\[
\|RF-\Fbar R\|_1
=\max_{s\in\Xc}\|(RF-\Fbar R)e_s\|_1
\leq\Delta_\Omega(F),
\]
which proves \eqref{eq:reductiondefectbound}.
The bound \eqref{eq:weightindependentbound} then follows
directly from \eqref{eq:AggBound}.
\end{IEEEproof}

Notice that, while the reduction defect $RF-\Fbar R$
depends on both the partition and the associated weights,
the bound in \eqref{eq:reductiondefectbound} only depends
on the partition. The quantity $\Delta_\Omega(F)$ can
thus be used as a criterion for selecting a partition
independently of the choice of the embedding map. If only the aggregate probabilities are of interest, we can use \eqref{eq:weightindependentbound} to assess the partition before choosing the reference probability. If we also wish to reconstruct the original distribution, this choice may affect both the initial error and the term $\|FJ-J\Fbar\|_1$ in \eqref{eq:errBound}.

\section{Two illustrative examples}
\subsection{Equivalence of non-reconstructing aggregations}
The following example shows that the equivalence of the two methods is not restricted to dynamically exact cases. Let $a\in [-0.2,0.2]$ and $b\in [-0.3,0.3]$ be two real parameters and consider the following evolution matrix:
\begin{equation}\label{eq:exampleF}
F=\begin{bmatrix}
0.2 +a&0.4 -a &0.3 +b&0.4\\
0.4&0.2&0.4-b&0.3\\
0.2-a&0.2+a&0.1&0.2\\
0.2&0.2&0.2&0.1
\end{bmatrix}.
\end{equation}
Consider the aggregation determined by the partition $\sigma_1=\{1,2\}$, $\sigma_2=\{3,4\}$ and uniform weights, thus:
\begin{equation*}
R=\begin{bmatrix}1&1&0&0\\0&0&1&1\end{bmatrix},\quad
J=\frac12\begin{bmatrix}1&0\\1&0\\0&1\\0&1\end{bmatrix},
\end{equation*}
with the following reduced evolution matrix:
\begin{equation*}
\Fbar=RFJ=\begin{bmatrix}0.6&0.7\\0.4&0.3\end{bmatrix}.
\end{equation*}
Computing the intertwining characterizations of Proposition \ref{prop:wsp}, {we obtain}
{\small\setlength{\arraycolsep}{3pt}
\begin{equation*}
FJ-J\Fbar=
\begin{bmatrix}
0&b/2\\0&-b/2\\0&0\\0&0
\end{bmatrix} \quad RF-\Fbar R = \begin{bmatrix}
    a&-a&0&0\\-a&a&0&0
\end{bmatrix}
\end{equation*}}
{These two matrices show that the aggregation is dynamically exact if and only if $b=0$ (exact lumpability, since the weights are uniform), and ordinarily lumpable if and only if $a=0$.} Nonetheless, independently {of} the parameters $a,b$, the aggregation is {equivalent to the algebraic one} associated with $\Ac=\spanop\{(1,1,0,0)^T,(0,0,1,1)^T\}$ and $p=\tfrac14\1_4$, showing that the equivalence holds independently of the aggregation property.
In this example,
\[
\Delta_\Omega(F)=4|a|,\;\;
\|RF-\Fbar R\|_1=2|a|,\;\;
\|FJ-J\Fbar\|_1=|b|.
\]
Hence the sensitivity of the reduced dynamics to the choice of the embedding and the discrepancy governing the reconstruction error can be varied independently.

\subsection{A reconstructing and non-dynamically exact aggregation}
The following example shows that dynamic exactness is not  necessary to reconstruct {a prescribed trajectory}.
Consider the Markov chain with the following evolution matrix:
\begin{equation*}
     F = \begin{bmatrix}
        1/2 & 0 & 1\\
        0 & 1 & 0\\
        1/2 & 0 & 0
    \end{bmatrix},
\end{equation*}
with initial condition ${p}_0 = \begin{bmatrix}  1/2&1/4&1/4 \end{bmatrix}^T$. {Since $Fp_0=p_0$, the reachable space is $\spanop\{p_0\}$. We can then choose the aggregation associated with} $\Ac = \spanop\{(1,0,0)^T,(0,1,1)^T\}$ and {$p = \frac{1}{3}\1_3$, which leads} to the following evolution matrix:
\begin{equation*}
    \check{F}  = \begin{bmatrix} 1/2 & 1/2 \\ 1/2 & 1/2 \end{bmatrix}
\end{equation*}
In this case, the intertwining relations read:
{\small\setlength{\arraycolsep}{2pt}
\begin{equation*}
    FJ-J\Fbar=
\begin{bmatrix}
        0&0\\-1/4 &1/4\\
        1/4 &-1/4
    \end{bmatrix} \quad RF-\Fbar R = \begin{bmatrix}
    0&-1/2&1/2\\0&1/2&-1/2
\end{bmatrix}.
\end{equation*}}
Thus, the aggregation is neither dynamically exact nor {ordinarily} lumpable. However, we note that the aggregation leads to a null error. Indeed, $p_0=J\pbar_0$ with $\pbar_0=Rp_0$, and both $p_0$ and $\pbar_0$ are fixed points of $F$ and $\Fbar$, respectively. Hence $p(t)=J\pbar(t)=p_0$ for all $t\ge0$.

\ifUseJournal\else\balance\fi
\section{Conclusion and Outlook}

The results presented in this note organize some existing  approaches to aggregation of finite Markov chains in a geometric system-theoretic framework, while making the relation with the algebraic  reduction method explicit, extending its scope to approximate reductions, and highlighting its generality.  In particular, we have
shown that {the canonical factorizations in \eqref{eq:algRJ}} are equivalent to
{full-support }weighted state-space partitions, and that the information they preserve can be characterized in terms of invariance properties and commutation relations involving the associated projection. The distinction
between reduction and reconstruction properties remains
relevant beyond exact reduction, as shown by the bounds on
the approximation errors and on the sensitivity of the
reduced dynamics to the choice of reference weights.

The proposed framework opens new directions for
further investigations. A first one concerns the design of
approximate reductions: the distinction between reduction
and reconstruction errors, and the {interpretation of the indices} that characterize the distance from the desired aggregation (as $\Delta_\Omega(F)$ above),  suggest new ways for selecting the partition
and the reference weights taking into account the information to
be preserved.
A second direction concerns parametric or controlled Markov processes,
where one would seek a common algebraic reduction for a
family of transition matrices, preserving selected dynamical
properties under admissible control actions.

Perhaps the most compelling development is the extension
to noncommutative probability spaces. While state-space
partitions have no direct counterpart in quantum mechanics,
conditional expectations and their factorizations provide
a natural means of constructing physically admissible
reduced models. Building on the existing {\em exact} algebraic
reduction methods
\cite{grigoletto2025quantum,grigoletto2024conditional,
grigoletto2025continuous,grigolettopellegrini},
as well as their recent asymptotic extensions
\cite{adiabatic-algebraic}, it would be of particular interest
to determine which of the aggregation properties studied
here admit natural {noncommutative counterparts}, and how these can
be exploited to construct approximate, yet {physically admissible},
descriptions of open quantum systems.

\bibliographystyle{IEEEtran}
\bibliography{Aggregation_Revised}

\end{document}